\documentclass[11pt,a4paper]{article}
\usepackage[margin=28mm]{geometry}
\usepackage[T1]{fontenc}
\input{glyphtounicode}
\usepackage{amsmath}
\usepackage{newtxtext}
\usepackage[varvw]{newtxmath}
\usepackage{graphicx}
\usepackage{booktabs,multirow}
\usepackage{xcolor}
\usepackage{enumitem}
\usepackage{tikz}
\usetikzlibrary{arrows.meta,positioning,calc,fit,backgrounds,shapes.geometric,decorations.pathreplacing,patterns}
\usepackage{pgfplots}
\usepgfplotslibrary{groupplots}
\pgfplotsset{compat=1.17}
\usepackage{algorithm}
\usepackage[noend]{algpseudocode}
\usepackage[numbers,sort&compress]{natbib}
\usepackage[hidelinks]{hyperref}

\newcommand{\papertitle}{Coordinated KV Cache Residency and Adaptive Prefix Eviction for Agentic LLM Serving}
\hypersetup{
  pdftitle={\papertitle},
  pdfauthor={Chaofan Ling, Xuebing Yu, Yingquan Wang, Entong Li, Shihao Zhang, Lina Lu,
    Rongzhao Zhang, Shiliang Fan, Cong Pan, Xianggen Cheng, Li Zeng},
  pdfkeywords={KV cache, buffer management, cache eviction, tiered memory, LLM agents}
}

\definecolor{cNPU}{HTML}{2463A6}
\definecolor{cRemote}{HTML}{5B9BD5}
\definecolor{cCPU}{HTML}{C87827}
\definecolor{cAPP}{HTML}{24866A}
\definecolor{cGray}{HTML}{8A9099}
\definecolor{cRed}{HTML}{B5404A}

\newcommand{\sys}{\textsc{CoRE}}
\newcommand{\app}{\textsc{APP}}
\newcommand{\lcp}{\operatorname{LCP}}

\DeclareMathOperator*{\argmax}{arg\,max}
\algrenewcommand\algorithmicrequire{\textbf{Input:}}
\algrenewcommand\algorithmicensure{\textbf{Output:}}

\title{\bfseries\papertitle}
\author{%
  Chaofan Ling\textsuperscript{1},
  Xuebing Yu\textsuperscript{1},
  Yingquan Wang\textsuperscript{1},
  Entong Li\textsuperscript{1},
  Shihao Zhang\textsuperscript{1},\\
  Lina Lu\textsuperscript{2},
  Rongzhao Zhang\textsuperscript{2},
  Shiliang Fan\textsuperscript{2},
  Cong Pan\textsuperscript{2},
  Xianggen Cheng\textsuperscript{2},
  Li Zeng\textsuperscript{1,*}\\[5pt]
  \small \textsuperscript{1}Shenzhen Research Institute of Big Data\\
  \small \textsuperscript{2}Huawei Technologies Co., Ltd.\\[4pt]
  \footnotesize \texttt{\{lingchaofan,yuxuebing,wangyingquan,lientong,zhangshihao\}@sribd.cn}\\
  \footnotesize \texttt{\{sune.lulina,zhangrongzhao1,fanshiliang1,pancong3,chengxianggen\}@huawei.com}\\
  \footnotesize \textsuperscript{*}Contact author: \href{mailto:zengli@sribd.cn}{\texttt{zengli@sribd.cn}}%
}
\date{}

\begin{document}
\maketitle

\begin{abstract}
Agentic LLM workloads send long multi-turn prompts with short outputs, so reusing the key--value (KV) cache of repeated prefixes is the main lever for reducing time-to-first-token (TTFT). Serving systems spread this cache over the accelerator memory of multiple data-parallel instances and a shared host-memory pool, yet use the aggregate capacity poorly: tiers keep duplicate copies, instances cannot see each other's caches, and eviction policies model prefix reuse only coarsely. We formulate multi-instance KV caching as maximizing reachable prefix reuse under a global memory budget. CoRE (Coordinated Residency Engine) manages each KV block as one globally shared logical object that every instance can reach, and reclaims duplicate copies first. APP (Adaptive Prefix Portfolio) evicts first the suffixes that context rewriting has made unusable, measures revisit gaps in interleaved requests rather than elapsed time alone, and switches online among three return-time models. On four agentic coding workloads served by vLLM with Mooncake, CoRE reduces mean TTFT by up to 38\% with a host tier and 52\% without one, and APP alone reduces it by up to 34\%. In simulation, APP raises the contiguous-prefix hit rate by 6.4 points over LRU.
\end{abstract}

\section{Introduction}\label{sec:intro}

Agents built on large language models (LLMs) have become a major source of inference traffic. Each agent call resends the entire interaction history, so requests have long inputs and short outputs: in the AgentX benchmark built by SemiAnalysis from real agentic coding traces, the median request carries 142K input tokens but produces only 444 output tokens~\cite{semianalysis2026agentx}. Reducing the Time-to-first-token (TTFT) dominated by prefill is therefore particularly important. Prefix caching retains the key--value (KV) tensors computed during prefill and reuses them for later requests that share the same token prefix~\cite{kwon2023pagedattention,zheng2024sglang}. Since consecutive calls of an agent session differ only by a short suffix, KV reuse is the main lever for reducing TTFT in agentic serving.

The benefit of prefix caching is bounded by how much KV state the system can retain. For Qwen3-30B-A3B~\cite{yang2025qwen3}, a single 142K-token context occupies about 13\,GB of KV state, so cached state soon exceeds accelerator high-bandwidth memory (HBM). Deployments therefore add a shared host-memory KV pool~\cite{qin2025mooncake,gao2024cachedattention,liu2025lmcache} and scale out with multiple data-parallel instances. The KV cache thus becomes a buffer pool spanning memory tiers and serving instances, and, as in database buffer management~\cite{oneil1993lruk,megiddo2003arc,zhou2021spitfire,hao2024tiered}, the question is how to use a fixed memory budget so that as much reusable prefix as possible remains available to the requests that need it. We call this goal the \emph{global utilization efficiency} of the KV cache.

In the stack we study, vLLM with a Mooncake store, each tier and each instance is managed as an independent cache. KV state is copied to host memory as soon as prefill completes and stays there after being loaded back, so the host pool mirrors HBM rather than extending it, and a prefix cached in another instance's HBM is recomputed or reloaded whenever a session's next request lands elsewhere. Cache-aware schedulers can steer requests toward the instance that holds their prefix~\cite{srivatsa2025preble}, but they must balance locality against instance load. Moreover, discarding duplicates under isolation also removes the only path through which other instances reach the data. We present \sys{} (Coordinated Residency Engine), which manages each KV block as \emph{one globally shared logical object}: an inactive block is kept where every instance can reach it, without a mirrored copy in the other tier, and physical duplicates created by cross-instance reads are reclaimed first. Full deduplication across instances and memory tiers can substantially increase the effective capacity of the KV cache hierarchy, with greater potential gains as the number of instances increases.

A deduplicated pool is still finite, and its value depends on which prefixes the eviction policy keeps. Existing prefix-cache policies either rank blocks by recency or estimated reuse and break ties toward later positions~\cite{wang2025wild,ouyang2026unicache}, or reclaim trajectory tails in round-robin order~\cite{pan2026rrevict}. Agent traces reveal three properties that these policies do not capture. First, agent contexts are not strictly append-only: tool-output truncation, history compaction, and branch switching change an earlier part of the prompt and make the previously cached suffix unusable. Second, whether a session's blocks survive until its return depends on the number of competing requests in between rather than on elapsed time. Third, no single return-time model is best across workloads and capacities. We therefore design \app{} (Adaptive Prefix Portfolio), which evicts rewritten suffixes first and session tails before heads, scores sessions by return costs measured in requests or in time, and selects among three return-time models online.

This paper makes the following contributions:
\begin{itemize}[leftmargin=1.5em,topsep=2pt,itemsep=1pt,label=\textbullet]
  \item We formulate KV caching in tiered, multi-instance serving as a global utilization problem with a reachable-prefix cost model that exposes three coupled inefficiencies: cross-tier redundancy, cross-instance isolation, and reuse-unaware eviction (Section~\ref{sec:model}).
  \item We design \sys{}, which manages every KV block as one globally reachable logical object and reclaims duplicate copies first (Section~\ref{sec:core}), and \app{}, which combines rewrite-aware tail eviction, return costs on two time axes, and online model selection (Section~\ref{sec:app}).
  \item We implement both in vLLM with Mooncake and evaluate them on four agentic coding workloads (Section~\ref{sec:eval}). \sys{} reduces mean TTFT by 29--38\% on three long-context workloads with a host tier, by 39--52\% without one, and, with session-affinity routing, by a further 17--29\% relative to affinity routing alone on the three long-context workloads. \app{} alone reduces mean TTFT by up to 34\% and attains the highest contiguous-prefix hit rate among six simulated policies.
\end{itemize}

\section{Background and Problem Formulation}\label{sec:model}

\subsection{Multi-Instance Hierarchical KV Cache}\label{sec:bg}

\begin{figure}[t]
  \centering
\begin{tikzpicture}[
  font=\scriptsize, >={Stealth[length=1.6mm]},
  box/.style={draw=black!70, rounded corners=2pt, fill=#1},
  blk/.style={draw=black!60, minimum width=4.6mm, minimum height=4.6mm, inner sep=0pt, font=\scriptsize, fill=#1},
  bad/.style={circle, draw=cRed, fill=cRed!10, inner sep=0.6pt, font=\scriptsize\bfseries, text=cRed},
  lab/.style={align=center, inner sep=1pt, font=\scriptsize}]

  \node[box=cNPU!6, minimum width=4.5cm, minimum height=1.35cm, anchor=south west] (i1) at (0,0) {};
  \node[anchor=north west, font=\small\bfseries] at (i1.north west) {Instance 1};
  \node[anchor=north east] at (i1.north east) {HBM $N_1$ (LRU)};
  \foreach \i/\t/\c in {0/a_1/cNPU!45,1/a_2/cNPU!45,2/a_3/cNPU!45,3/b_1/cAPP!40,4/b_2/cAPP!40,5//white,6//white} {
    \node[blk=\c] at (0.45+\i*0.57,0.38) {$\t$};
  }

  \node[box=cNPU!6, minimum width=4.5cm, minimum height=1.35cm, anchor=south west] (i2) at (7.3,0) {};
  \node[anchor=north west, font=\small\bfseries] at (i2.north west) {Instance 2};
  \node[anchor=north east] at (i2.north east) {HBM $N_2$ (LRU)};
  \foreach \i/\t/\c in {0/c_1/cGray!35,1/c_2/cGray!35,2/c_3/cGray!35,3/b_1/cAPP!40,4//white,5//white,6//white} {
    \node[blk=\c] at (7.75+\i*0.57,0.38) {$\t$};
  }
  \node[lab, anchor=south] (req) at (9.3,1.6) {request of session $a$};
  \draw[->, thick] (req.south) -- (9.3,1.35);

  \draw[->, thick, dashed, cRed] (7.3,0.62) -- node[above=2pt, lab, text=black]{invisible} (4.5,0.62);
  \node[font=\normalsize\bfseries, text=cRed] at (5.9,0.62) {$\times$};
  \node[bad] at (5.9,0.2) {C2};

  \node[box=cCPU!10, minimum width=11.8cm, minimum height=1.0cm, anchor=south west] (host) at (0,-1.85) {};
  \node[anchor=north west, font=\small\bfseries] at (host.north west) {Shared host pool $H$};
  \foreach \i/\t/\c in {0/a_1/cNPU!45,1/a_2/cNPU!45,2/a_3/cNPU!45,3/b_1/cAPP!40,4/b_2/cAPP!40,5/c_1/cGray!35,6/c_2/cGray!35,7/c_3/cGray!35} {
    \node[blk=\c] (h\i) at (3.0+\i*0.57,-1.37) {$\t$};
  }
  \draw[cRed, thick] (h1.south west) -- (h1.north east) (h1.north west) -- (h1.south east);
  \node[bad] at (7.75,-1.37) {C1};
  \node[lab, anchor=west] at (8.0,-1.37) {mirrored copies};
  \node[bad] at (0.3,-1.47) {C3};
  \node[lab, anchor=west] at (0.55,-1.47) {$a_3$ unusable};

  \draw[->, thick, cCPU] (2.16,0.13) -- node[right, lab, text=black]{write-through} (2.16,-0.85);
  \draw[->, thick, cCPU] (10.6,-0.85) -- node[left, lab, text=black]{anchored load} (10.6,0.13);
\end{tikzpicture}
  \caption{Baseline multi-instance hierarchical KV cache, with write-through stores and anchored host loads. C1: the host pool mirrors HBM-resident blocks. C2: the next request of session $a$ reaches instance 2, which cannot see $a_1$--$a_3$ in $N_1$. C3: LRU evicts $a_2$ from $H$, so $a_3$ can no longer extend the prefix.}
  \label{fig:baseline}
\end{figure}
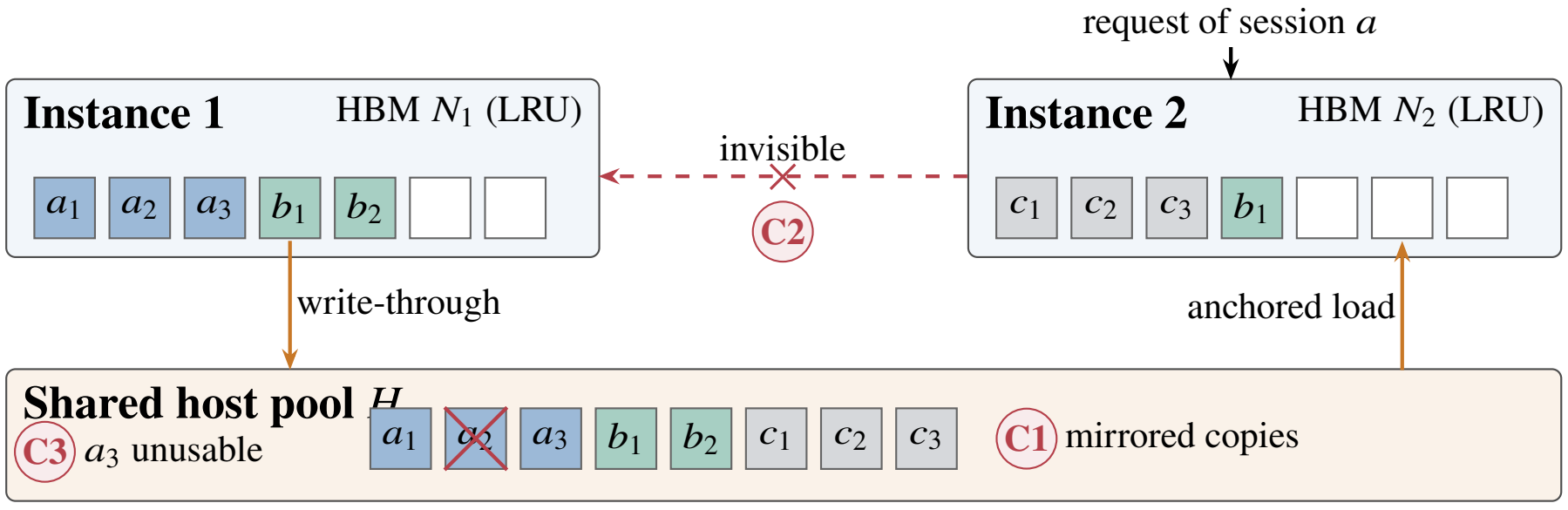

Engines store KV state in blocks of $B$ tokens and identify each full block by a chained hash $\eta_i=\mathrm{hash}(\eta_{i-1},\text{tokens}_i)$, so two blocks match only if their complete prefixes match~\cite{kwon2023pagedattention}. A request reuses the longest run of cached blocks starting at its first block and prefills the remainder; reuse is therefore \emph{prefix-closed}: a cached block is useful only if all earlier blocks are available. Blocks referenced by running requests are \emph{active}; after a request finishes, its blocks stay cached as \emph{inactive} entries until their space is reclaimed.

Fig.~\ref{fig:baseline} shows a common deployment scenario. $D$ data-parallel (DP) instances of one model each own a private HBM block pool $N_d$, and a KV connector attaches a host-memory pool $H$ shared by all instances, here the Mooncake store~\cite{qin2025mooncake}, which evicts a fraction of its objects when usage crosses a high watermark. The connector writes every prefilled block to $H$, looks up $H$ from the first block of a request, and retains the host copy after loading it into HBM; each pool evicts in LRU order, and the instances share no information about their HBM contents. This baseline leaves three inefficiencies.

\textbf{Cross-tier redundancy (C1).} Since prefilled blocks are mirrored to $H$ and host copies survive reloads, an inactive block usually resides in both tiers, and the distinct content of the hierarchy approaches the capacity of the larger tier rather than the sum of both.

\textbf{Cross-instance isolation (C2).} Consecutive requests within a session may be routed to different instances, while distinct sessions may share common system prompts or forked conversation histories. Although cache-aware scheduling improves local cache reuse (Section~\ref{sec:related}), it does not eliminate cross-instance cache isolation. A prefix residing in another instance's HBM must still be recomputed or retrieved from $H$, potentially resulting in redundant copies across multiple instances.

\textbf{Reuse-unaware eviction (C3).} Recency-based policies rank blocks independently, although evicting an interior block invalidates all blocks behind it. Prefix-aware refinements evict later blocks first, but the value of a block also depends on how soon its session returns relative to competing sessions and on whether its content will still match after the context is rewritten.

The three problems are interdependent: removing duplicates under isolation also deletes the host copies through which other instances reach a block, removing isolation frees no capacity, and eviction determines how much reusable prefix the freed capacity retains.

\subsection{Problem Formulation}

Let $\mathcal{L}=\{N_1,\dots,N_D,H\}$ be the storage locations, where location $\ell$ holds $K_\ell$ blocks, and let $x_{b,\ell}(t)\in\{0,1\}$ indicate whether a copy of block $b$ resides in $\ell$ at time $t$. A request $r$ with full blocks $(b_1,\dots,b_{n_r})$, numbered from 1, runs on instance $d(r)$, which can access $\mathcal{A}_{d}\subseteq\mathcal{L}$: $N_d$, the pool $H$ if attached, and peer pools $N_{d'}$ only if cross-instance access exists. The reusable length of $r$ is its \emph{reachable frontier}
\begin{equation}\label{eq:frontier}
  h(r)=\max\bigl\{k\in\{0,\dots,n_r\}:\ \forall i\le k,\ \exists \ell\in\mathcal{A}_{d(r)}\ \text{with}\ x_{b_i,\ell}(t_r)=1\bigr\},
\end{equation}
so $h(r)=0$ when no accessible location holds $b_1$. Fetching a reachable block into instance $d$ costs $\tau_{\ell\to d}$, which is zero from $N_d$, $\tau_{\mathrm{peer}}$ from a peer's HBM, and $\tau_{\mathrm{host}}$ from $H$; every block beyond the frontier is recomputed at cost $\tau_{\mathrm{rec}}$, even if it resides somewhere. The KV-related prefill cost of $r$ is
\begin{equation}\label{eq:cost}
  T(r)=\sum_{i=1}^{h(r)}\ \min_{\ell\in\mathcal{A}_{d(r)}:\,x_{b_i,\ell}=1}\tau_{\ell\to d(r)}\;+\;\bigl(n_r-h(r)\bigr)\,\tau_{\mathrm{rec}}.
\end{equation}
For long contexts $\tau_{\mathrm{rec}}\gg\tau_{\mathrm{host}},\tau_{\mathrm{peer}}$, so minimizing $T$ is dominated by maximizing $h$. A cache management policy $\pi=(\pi_{\mathrm{res}},\pi_{\mathrm{ev}})$ consists of a \emph{residency policy}, which decides when copies are created, moved, deleted, and made visible (i.e., $x$ and $\mathcal{A}_d$), and an \emph{eviction policy}, which selects a victim when a pool is full. The goal is to minimize $\mathbb{E}\bigl[\sum_{r}T(r)\bigr]$ subject to $\sum_{b}x_{b,\ell}(t)\le K_\ell$ for all $\ell$ and $t$. With $U(t)=|\{b:\sum_\ell x_{b,\ell}(t)\ge1\}|$ distinct resident blocks and $\Delta(t)=\sum_{b,\ell}x_{b,\ell}(t)-U(t)$ redundant copies, the capacity constraints imply $U(t)\le\sum_{\ell}K_\ell-\Delta(t)$, which bounds the \emph{effective utilization} $\phi(t)=U(t)/\sum_\ell K_\ell$ of the hierarchy. Active blocks must stay in their instance and copies coexist during transfers, so the ideal deduplicated model applies to inactive blocks:
\begin{equation}\label{eq:single}
  \textstyle\sum_{\ell\in\mathcal{L}}x_{b,\ell}(t)\le1\qquad\text{for every inactive block $b$ not involved in a transfer.}
\end{equation}
Under Eq.~\eqref{eq:single}, $\Delta$ counts only active and in-flight copies, and $U$ can approach $\sum_\ell K_\ell$. \sys{} (Section~\ref{sec:core}) is a residency policy that pursues this model with $\mathcal{A}_d=\mathcal{L}$ for every instance, and \app{} (Section~\ref{sec:app}) is an eviction policy that aims to increase the expected frontier of future requests within the resulting pool.

\section{\sys{}: Globally Shared KV Residency}\label{sec:core}

\begin{figure}[t]
  \centering
\begin{tikzpicture}[
  font=\scriptsize, >={Stealth[length=1.6mm]},
  box/.style={draw=black!70, rounded corners=2pt, fill=#1},
  blk/.style={draw=black!60, minimum width=3.4mm, minimum height=3.4mm, inner sep=0pt, fill=#1},
  num/.style={circle, draw=black, fill=white, inner sep=0.5pt, font=\scriptsize\bfseries},
  lab/.style={align=center, inner sep=1pt}]

  \node[box=cNPU!6, minimum width=4.2cm, minimum height=1.75cm, anchor=south west] (rd) at (0,0) {};
  \node[anchor=north west, font=\small\bfseries] at (rd.north west) {Instance $d$};
  \node[box=white, minimum width=3.8cm, minimum height=0.5cm, lab] (schd) at (2.1,1.05)
       {Scheduler: joint frontier lookup};
  \foreach \i/\c in {0/cNPU,1/cNPU,2/cNPU,3/cRemote,4/cRemote,5/cCPU,6/white,7/white} {
    \node[blk=\c] (d\i) at (0.55+\i*0.43,0.38) {};
  }
  \node[anchor=east] at (4.15,0.68) {HBM $N_d$};

  \node[box=cNPU!6, minimum width=4.2cm, minimum height=1.75cm, anchor=south west] (rp) at (7.6,0) {};
  \node[anchor=north west, font=\small\bfseries] at (rp.north west) {Instance $d'$};
  \node[box=white, minimum width=3.8cm, minimum height=0.5cm, lab] (schp) at (9.7,1.05)
       {Scheduler: register / unregister};
  \foreach \i/\c in {0/cNPU,1/cNPU,2/cNPU,3/cNPU,4/cNPU,5/white,6/cGray!40,7/white} {
    \node[blk=\c] (p\i) at (8.15+\i*0.43,0.38) {};
  }
  \node[anchor=east] at (11.75,0.68) {HBM $N_{d'}$};

  \node[box=cNPU!12, minimum width=3.4cm, minimum height=0.7cm, lab] (dir) at (5.9,2.3)
       {\small\textbf{Global directory} $\mathcal{G}$};

  \node[box=cCPU!10, minimum width=11.8cm, minimum height=0.7cm, anchor=south west] (host) at (0,-1.5) {};
  \node[lab, anchor=west, font=\small] at (0.15,-1.15) {\textbf{Shared host pool} $H$ (Mooncake store)};
  \node[box=cAPP!20, lab, anchor=east, minimum height=0.5cm, font=\small] (appb) at (11.65,-1.15) {\textbf{\app{}}: victim selection};

  \draw[->, thick] (schd.north) |- node[above, pos=0.75]{lookup} (dir.west);
  \node[num] at (2.1,1.9) {1};
  \draw[->, thick, cGray, dashed] (schp.north) |- node[above, pos=0.75, text=black]{update} (dir.east);
  \node[num] at (9.7,1.9) {6};
  \draw[->, very thick, cRemote] (7.6,0.38) -- node[below, text=black, lab]{peer read} (4.2,0.38);
  \node[num] at (5.9,0.68) {2};
  \draw[->, very thick, cCPU] (1.0,-0.8) -- node[left, text=black, lab]{load} (1.0,0.2);
  \node[num] at (1.25,-0.3) {3};
  \draw[->, thick, cCPU, dashed] (2.6,0.2) -- node[right, text=black, lab]{drop} (2.6,-0.8);
  \node[num] at (2.35,-0.3) {4};
  \draw[->, very thick, cNPU] (9.6,0.2) -- node[right, text=black, lab]{demote} (9.6,-0.8);
  \node[num] at (9.35,-0.3) {5};

  \node[blk=cNPU, label={right:local hit}] at (4.1,-0.55) {};
  \node[blk=cRemote, label={right:peer read}] at (5.45,-0.55) {};
  \node[blk=cCPU, label={right:host load}] at (6.95,-0.55) {};
  \node[blk=white, label={right:free}] at (8.35,-0.55) {};
\end{tikzpicture}
  \caption{Architecture and request pipeline of \sys{}: directory lookup (\textcircled{\scriptsize 1}), peer read (\textcircled{\scriptsize 2}), host load (\textcircled{\scriptsize 3}) and drop (\textcircled{\scriptsize 4}), demotion of a block without another copy (\textcircled{\scriptsize 5}), and directory updates (\textcircled{\scriptsize 6}). \app{} selects the victims of the host pool.}
  \label{fig:core}
\end{figure}
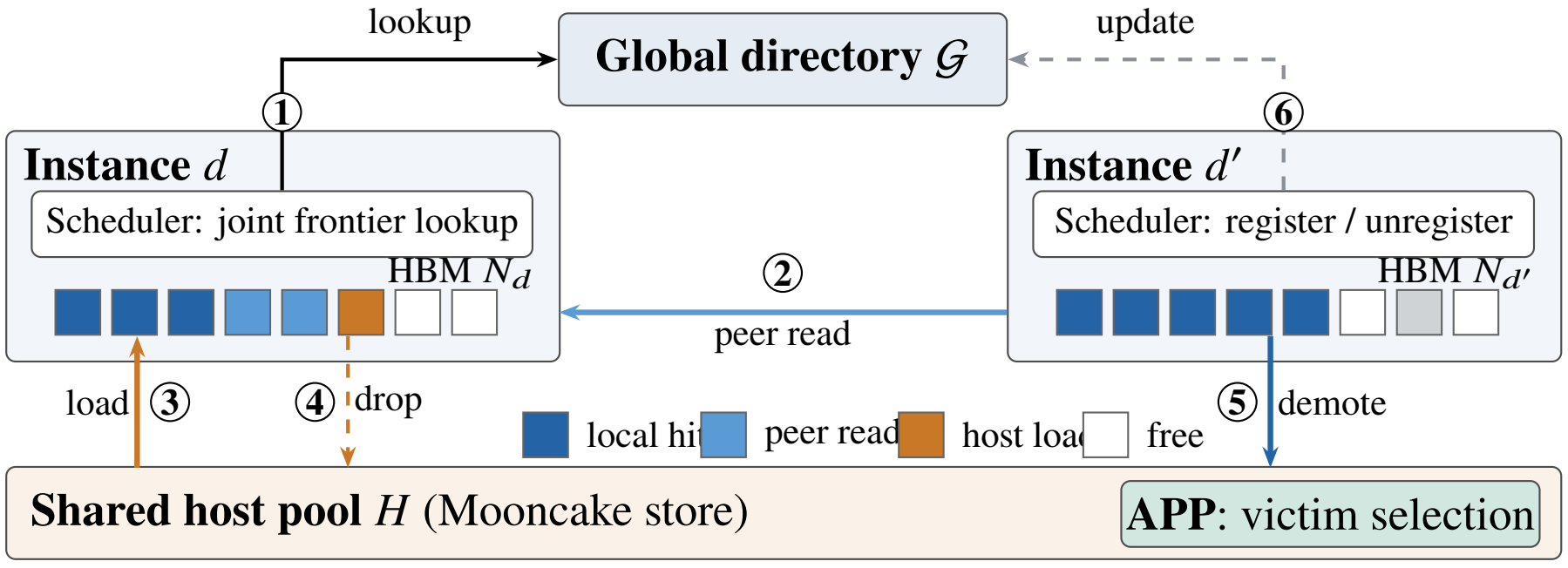

\sys{} manages the HBM pools of all instances and the shared host pool as one logical KV store in which each KV block is a \emph{globally shared logical object}: an inactive block is reachable from every instance, and the hierarchy aims to hold it once, as in the ideal model of Eq.~\eqref{eq:single}. It removes the mirror between tiers (Section~\ref{sec:single}) and the isolation between instances (Section~\ref{sec:global}) and composes both into one request pipeline (Fig.~\ref{fig:core}).

\subsection{Cross-Tier Residency}\label{sec:single}

\textbf{Eviction-triggered demotion.} Write-through mirroring copies every prefilled block to the host pool while the block still resides in HBM. \sys{} instead treats the host pool as a victim tier~\cite{wong2002exclusive}: a block is written to host memory only when HBM evicts it and only if neither the host pool nor another instance holds a copy (Section~\ref{sec:global}). The write completes before the HBM space is reused, so demotion never loses a block, and since blocks reused while still in HBM are never written, the host write volume equals the eviction volume rather than the prefill volume.

\textbf{Drop-after-load.} When a request reuses a host block, \sys{} deletes the host copy once the load into HBM has completed and been verified. A failure therefore leaves at most a redundant copy, which the host pool later evicts, and never loses a block. Together with demotion, this removes the cross-tier duplicate that each promotion would otherwise create (Fig.~\ref{fig:lifecycle}a).

\textbf{Capacity gain.} Consider one instance with an HBM pool of $K_N$ blocks and a host pool of $K_H$ blocks, both evicting in recency order. Under write-through mirroring, both pools keep the most recent blocks, so the smaller pool's content is essentially a subset of the larger one's and $U_{\mathrm{wt}}\approx\max(K_N,K_H)$. In the ideal deduplicated model, $\Delta=0$ and $U\le K_N+K_H$, which bounds the gain by $G=(K_N+K_H)/\max(K_N,K_H)\in(1,2]$; with equal pools, the hierarchy can retain up to twice as much reusable KV state.

\subsection{Global HBM Sharing}\label{sec:global}

\textbf{Global directory.} Without the host mirror, blocks cached in one instance's HBM would be invisible to all others. \sys{} keeps them reachable with a global directory $\mathcal{G}$ that maps the hash of every cached HBM block to its locations $(d,\textit{block id})$. Instances register and unregister blocks as they cache and evict them, consult $\mathcal{G}$ to locate prefix blocks held by peers, and read these blocks directly from peer HBM, coalescing contiguous blocks into single transfers to reduce per-transfer overhead.

\textbf{Sharing gain.} In theory, the benefit of sharing grows with the number of instances. Suppose that a session's prefix resides in $N_{d_s}$ and that load-based dispatching places the session's next request $r$ on any of the $D$ instances with equal probability, independently of $d_s$. Without sharing, $\mathcal{A}_{d(r)}$ contains $N_{d_s}$ only if $d(r)=d_s$; with $\mathcal{G}$, it always does. For HBM pools of $K_N$ blocks each, sharing therefore changes
\begin{equation}\label{eq:share}
  \Pr\bigl[N_{d_s}\in\mathcal{A}_{d(r)}\bigr]:\ 1/D\ \to\ 1,\qquad \textstyle\sum_{\ell\in\mathcal{A}_{d(r)}\setminus\{H\}}K_\ell:\ K_N\ \to\ D\,K_N.
\end{equation}
Without sharing, a fraction $1-1/D$ of the requests (75\% for $D=4$) cannot reuse the HBM-resident prefix and must reload it from $H$ or recompute it, which also creates another copy. With sharing, every request can read the prefix from the peer at a cost of $\tau_{\mathrm{peer}}\ll\tau_{\mathrm{rec}}$ per block, and the HBM capacity available to each request grows linearly with $D$.

\textbf{Multi-copy residency.} After a peer read, the block resides in both HBM pools. Rather than migrating it, \sys{} deliberately keeps both copies as an engineering trade-off with two benefits. First, later requests on the reading instance hit the block in local HBM and avoid a second peer transfer. Second, the read path needs no cross-instance deletion, which, under concurrent instances and asynchronous directory updates, could race and remove every copy of the block. The duplicates do not break the single-copy principle of Eq.~\eqref{eq:single}: \sys{} treats them as one logical object and reclaims them first. An instance that needs space evicts blocks that $\mathcal{G}$ also lists at another instance, which reduces $\Delta$ without losing reachability, and evicts a block without another HBM copy only when no duplicate remains in its pool. Duplicates therefore occupy only capacity that distinct blocks do not need.

\begin{figure}[t]
  \centering
\begin{tikzpicture}[
  font=\scriptsize, >={Stealth[length=1.4mm]},
  st/.style={draw=black!70, rounded corners=2pt, minimum width=1.15cm, minimum height=0.5cm, align=center, inner sep=1pt, font=\scriptsize, fill=#1},
  blk/.style={draw=black!60, minimum width=5.0mm, minimum height=5.0mm, inner sep=0pt, fill=#1},
  cnt/.style={font=\scriptsize, text=black!65},
  arr/.style={font=\scriptsize, above, inner sep=1.5pt}]

  \node[anchor=west, font=\small\bfseries] at (-0.35,1.6) {(a) Residency of one block};
  \node[anchor=east, align=right] at (0.95,0.85) {Baseline};
  \node[st=cGray!25] (a1) at (1.65,0.85) {HBM+host};
  \node[st=cCPU!20]  (a2) at (3.8,0.85) {host};
  \node[st=cGray!25] (a3) at (5.95,0.85) {HBM+host};
  \draw[->] (a1) -- node[arr]{evict} (a2);
  \draw[->] (a2) -- node[arr]{reload} (a3);
  \foreach \x/\t in {1.65/2 copies, 3.8/1 copy, 5.95/2 copies} {\node[cnt] at (\x,0.43) {\t};}
  \node[anchor=east, align=right] at (0.95,-0.1) {\sys{}};
  \node[st=cNPU!20] (c1) at (1.65,-0.1) {HBM};
  \node[st=cCPU!20] (c2) at (3.8,-0.1) {host};
  \node[st=cNPU!20] (c3) at (5.95,-0.1) {HBM};
  \draw[->] (c1) -- node[arr]{demote} (c2);
  \draw[->] (c2) -- node[arr]{promote} (c3);
  \foreach \x/\t in {1.65/1 copy, 3.8/1 copy, 5.95/1 copy} {\node[cnt] at (\x,-0.52) {\t};}

  \begin{scope}[xshift=7.05cm]
    \node[anchor=west, font=\small\bfseries] at (-0.3,1.6) {(b) Joint frontier lookup};
    \foreach \i/\c in {1/cNPU,2/cNPU,3/cNPU,4/cRemote,5/cRemote,6/cRemote,7/cCPU,8/cCPU} {
      \node[blk=\c, text=white] (f\i) at (\i*0.5-0.5,0.45) {$b_{\i}$};
    }
    \node[blk=white] (f9) at (4.0,0.45) {$b_{9}$};
    \node[text=black!70, anchor=west, inner sep=1pt] at (f9.east) {miss};
    \draw[very thick, cRed] (f8.north east) -- ++(0,0.22) node[above, inner sep=1pt, text=black]{$h=8$};
    \draw[decorate, decoration={brace, mirror, amplitude=2.5pt}] (f1.south west) -- node[below=2pt]{local} (f3.south east);
    \draw[decorate, decoration={brace, mirror, amplitude=2.5pt}] (f4.south west) -- node[below=2pt]{peer} (f6.south east);
    \draw[decorate, decoration={brace, mirror, amplitude=2.5pt}] (f7.south west) -- node[below=2pt]{host} (f8.south east);
    \node[text=cRed, anchor=west] at (-0.3,-0.62) {anchored host lookup: 0 blocks};
  \end{scope}
\end{tikzpicture}
  \caption{(a) Copies of one block under the write-through baseline and under \sys{}. (b) Joint frontier lookup on instance $d$: $b_1$--$b_3$ reside in local HBM, $b_4$--$b_6$ in peer HBM, and $b_7$--$b_8$ in the host pool, so $h=8$, whereas an anchored host lookup from $b_1$ finds nothing.}
  \label{fig:lifecycle}
\end{figure}
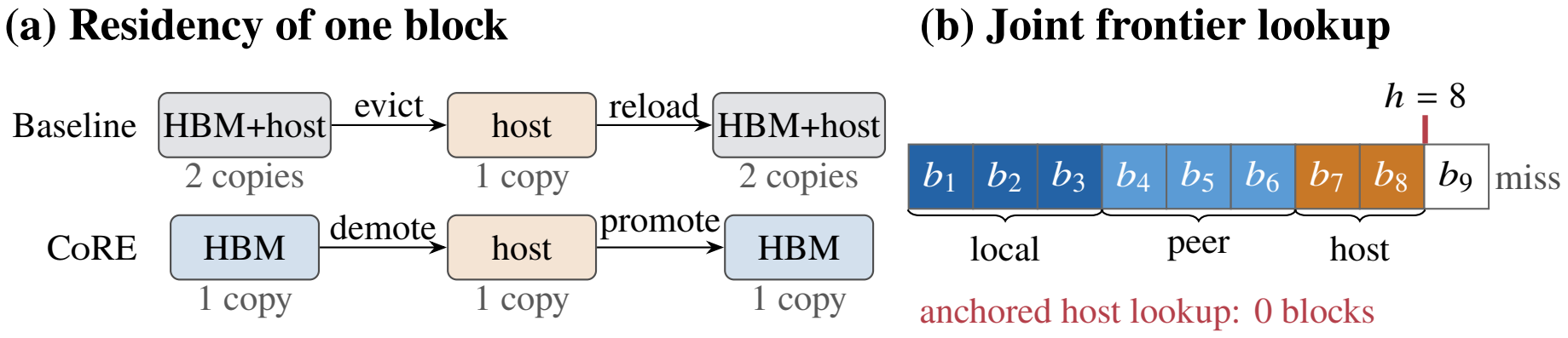

\medskip

In summary, \sys{} turns the isolated HBM pools and the shared host pool into one KV store in which each inactive block is a single logical object reachable from every instance: cross-tier residency keeps each block in one tier, global sharing makes it visible to all instances, and duplicate-first reclamation confines the copies created by peer reads to spare capacity. For each request (Fig.~\ref{fig:core}), \sys{} computes the frontier of Eq.~\eqref{eq:frontier} with $\mathcal{A}_d=\mathcal{L}$ in one ordered pass over local HBM, peer HBM via $\mathcal{G}$ (\textcircled{\scriptsize 1}), and $H$, which also covers prefixes spread across locations that an anchored host lookup misses (Fig.~\ref{fig:lifecycle}b). It then reads peer blocks (\textcircled{\scriptsize 2}), loads and drops host blocks (\textcircled{\scriptsize 3}, \textcircled{\scriptsize 4}), and registers new blocks in $\mathcal{G}$ (\textcircled{\scriptsize 6}); evictions reclaim duplicates first and demote unique victims (\textcircled{\scriptsize 5}), and \app{} selects the victims of $H$ (Section~\ref{sec:app}). Without $\mathcal{G}$, demotion and drop-after-load would remove the host copies through which other instances reach a block, and without them, $H$ would remain full of mirrors; together, they let $U$ approach $\sum_\ell K_\ell$ while every resident block remains reachable from every instance (Section~\ref{sec:eval-ablation}). Under session affinity, the benefit comes mainly from cross-tier residency (Section~\ref{sec:eval-affinity}).

\section{\app{}: Adaptive Prefix Portfolio Eviction}\label{sec:app}

\sys{} enlarges the distinct, reachable capacity; \app{} decides which prefixes occupy it. \app{} selects victims in a pool shared by many \emph{sessions} (agent trajectories), using the session identifier and arrival time of each request; we deploy it on the shared host pool, which observes how sessions interleave across all instances. Its design follows from three observations.

\textbf{O1: Content rewriting shortens the reusable prefix.} When tool-output truncation, history compaction, or branch switching changes an earlier part of the prompt, the longest common prefix (LCP) with the session's previous prompt ends before that prompt does, and the cached suffix behind the divergence point can no longer be reused. Prompt length does not reveal this loss, since a rewritten prompt can be longer than its predecessor; in the usage records of CATraces (Section~\ref{sec:workloads}), the input length of a session also drops between consecutive calls 403 times. A position-only rule ranks such invalid suffixes like any other tail.

\textbf{O2: Request gaps and time gaps diverge.} In one Codex session, revisit gaps of 5.82\,s and 5.66\,s span 17 and 5 requests of the global stream. Which axis is more regular also varies: the median coefficient of variation of revisit gaps is lower in seconds on SWE-agent (0.48 vs.\ 0.56) but lower in requests on SWE-rebench (1.12 vs.\ 1.15).

\textbf{O3: No single return-time model dominates.} Anticipating a regular session's return beats pure recency on average, yet loses in 5 of 12 development configurations; adding a wall-clock model raises the block hit rate of CATraces at 32K blocks (67.56\%$\to$68.31\%) but lowers that of Codex at 128K blocks (76.59\%$\to$76.32\%).

\begin{figure}[t]
  \centering
\begin{tikzpicture}[
  font=\scriptsize, >={Stealth[length=1.5mm]},
  blk/.style={draw=black!60, minimum width=3.6mm, minimum height=3.6mm, inner sep=0pt, fill=#1},
  cand/.style={draw=cRed, line width=1.1pt, minimum width=3.6mm, minimum height=3.6mm, inner sep=0pt, fill=#1},
  box/.style={draw=black!70, rounded corners=2pt, align=center, inner sep=2pt, fill=#1},
  grp/.style={anchor=east, align=right},
  note/.style={anchor=west, inner sep=1pt}]

  \draw[->, black!60] (1.6,2.7) -- node[above, inner sep=1pt]{position $p=1,2,\dots$} (4.0,2.7);
  \node[grp] at (1.45,2.35) {$\mathcal{P}_A$};
  \foreach \i in {0,...,4} {\node[blk=cNPU!55] at (1.8+\i*0.42,2.35) {};}
  \node[cand=cNPU!55] at (1.8+5*0.42,2.35) {};
  \node[note] at (4.2,2.35) {$E_{e}(A,p)$};
  \node[grp] at (1.45,1.85) {$\mathcal{P}_B$};
  \foreach \i in {0,...,1} {\node[blk=cAPP!55] at (1.8+\i*0.42,1.85) {};}
  \node[cand=cAPP!55] at (1.8+2*0.42,1.85) {};
  \node[note] at (4.2,1.85) {$E_{e}(B,p)$};
  \node[grp] at (1.45,1.35) {$\mathcal{S}$};
  \node[cand=cGray!40] at (1.8,1.35) {};
  \foreach \i in {1,...,2} {\node[blk=cGray!40] at (1.8+\i*0.42,1.35) {};}
  \node[note] at (4.2,1.35) {$E^{\mathrm{sh}}$ (LRU)};
  \node[grp] at (1.45,0.85) {$\mathcal{O}$};
  \node[blk=cCPU!45] at (1.8,0.85) {};
  \node[cand=cCPU!45] at (2.22,0.85) {};
  \node[note] at (4.2,0.85) {first};
  \node[cand=white, label={right:candidate}] at (1.8,0.35) {};

  \draw[decorate, decoration={brace, amplitude=3pt}, cRed] (5.75,2.55) -- (5.75,0.65);
  \node[box=white] (heap) at (6.75,1.6) {heap};
  \draw[->, cRed] (5.9,1.6) -- (heap.west);
  \node[box=cRed!10] (vic) at (6.75,0.55) {victim};
  \draw[->, thick] (heap) -- (vic);

  \node[box=cAPP!6, minimum width=3.9cm, minimum height=2.6cm, anchor=north west] (sel) at (8.1,2.8) {};
  \node[anchor=north west, font=\small\bfseries] at (sel.north west) {Model selector};
  \foreach \y/\e/\t/\ka/\kb in {2.1/E0/request axis/1.25/0.55, 1.57/E1/recency/0.65/1.05, 1.04/E2/wall clock/1.45/0.4} {
    \node[anchor=west, inner sep=1pt] at (8.15,\y+0.15) {\textbf{\e}: \t};
    \fill[cNPU!55] (9.9,\y+0.1) rectangle ++(\ka,0.12);
    \fill[cAPP!55] (9.9,\y-0.05) rectangle ++(\kb,0.12);
    \node[anchor=west, inner sep=1pt] at (8.15,\y-0.13) {$k_{e,A},k_{e,B}$};
  }
  \node[anchor=west, inner sep=1pt] at (8.15,0.55) {$\hat h_e\!=\!\min(k_{e,s},\lambda)\ \to\ J_e$};
  \node[anchor=west, inner sep=1pt] at (8.15,0.3) {$e_{t+1}=\arg\max_e J_e$};
  \draw[->, thick, cAPP] (sel.west |- heap.east) -- node[above, text=black, inner sep=1pt]{$e_t$} (heap.east);
\end{tikzpicture}
  \caption{Structure of \app{}: block groups and victim selection (left) and three shadow models for online model selection (right). Scores and feedback are defined in Sections~\ref{sec:app-evict}--\ref{sec:app-select}.}
  \label{fig:app}
\end{figure}
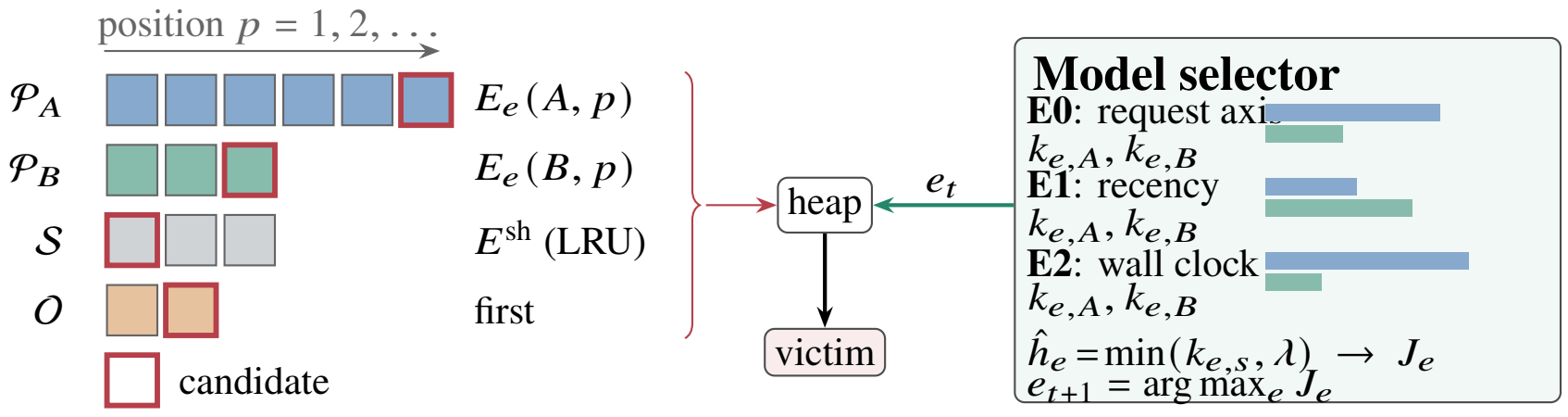

\subsection{Eviction Model}\label{sec:app-evict}

\textbf{Groups and candidates.} Every cached block belongs to one group (Fig.~\ref{fig:app}). A block inserted on a miss joins the \emph{private} group $\mathcal{P}_s$ of the inserting session $s$ and records its prompt position $p\ge1$. A private block that another session reuses moves to the \emph{shared} group $\mathcal{S}$, since one session's return time captures only part of its demand; such blocks are rare but account for 17.8--18.8\% of block accesses on SWE-rebench and SWE-agent. When session $s$ returns with an LCP of $\lambda$ blocks shorter than its previous prompt, its private blocks at $p>\lambda$ move to the \emph{obsolete} group $\mathcal{O}$ (O1), which is evicted first but stays resident in case the old branch returns. Each private group exposes its highest resident position as candidate to a heap over all groups.

\textbf{Retention-aware score.} \app{} divides each session's prompt into $M=8$ relative-position bins and keeps a retention estimate $q_s[j]$, $j=0,\dots,M-1$, of the fraction of bin $j$ that the next request of $s$ will share, starting at $q_s[j]=1$. With $L_s$ the latest prompt length of $s$ in blocks and $N_s$ its number of requests, a block at position $p\in\{1,\dots,L_s\}$ falls into bin $j_s(p)=\min\bigl(M-1,\lfloor M(p-1)/L_s\rfloor\bigr)$, and under model $e$ the private candidate at position $p$ scores
\begin{equation}\label{eq:score}
  E_e(s,p)=\frac{W_{e,s}}{q^{\mathrm{eff}}_s(p)},\qquad
  q^{\mathrm{eff}}_s(p)=\max\Bigl(q_s\bigl[j_s(p)\bigr],\ \frac{1}{N_s+1}\Bigr).
\end{equation}
The largest score is evicted: the return cost $W_{e,s}>0$ (Section~\ref{sec:app-models}) grows the less likely $s$ is to return soon, a low retention estimate raises the score of positions unlikely to match, and the floor bounds the influence of a single rewrite on a young session. On the $n$-th return of $s$ with LCP $\lambda$ against a previous length $L>0$, bin $j$ spans the positions between $u_j=jL/M$ and $z_j=(j+1)L/M$ and updates its estimate with the fraction it retained:
\begin{equation}\label{eq:retention}
  y_j=\frac{\max\bigl(0,\min(z_j,\lambda)-u_j\bigr)}{z_j-u_j},\qquad
  q_s[j]\leftarrow q_s[j]+\frac{y_j-q_s[j]}{\sqrt{n}}.
\end{equation}
Since the observations are non-increasing in $j$ and all bins use the same step, so are the estimates; $E_e(s,p)$ is thus non-decreasing in $p$, and the resident tail is always a session's best victim. For append-only sessions $q_s\equiv1$ and the score reduces to $W_{e,s}$.

\textbf{Victim selection.} If $\mathcal{O}$ is non-empty, its highest-position block is evicted. Otherwise, \app{} compares the private candidates with the least recently used block $b$ of $\mathcal{S}$, scored by its idle time on the axis of the current model $e_t$:
\begin{equation}\label{eq:shared}
  E^{\mathrm{sh}}(b)=\begin{cases}\max(1,\,t-t_b) & e_t\in\{\mathrm{E0},\mathrm{E1}\},\\ 10^{-3}+\max(0,\,\tau_t-\tau_b) & e_t=\mathrm{E2},\end{cases}
\end{equation}
where $t$ and $\tau_t$ are the current request index and arrival time and $t_b,\tau_b$ those of the last access to $b$. Ties are broken toward the group whose last request is older and then toward the later-observed session.

\subsection{Three Return-Cost Models}\label{sec:app-models}

The models differ only in $W_{e,s}$. Following O2, \app{} maintains running moments of the revisit gap $\delta$ on the request axis (difference of global request indices) and on the wall clock, per session and over all sessions; the $n$-th sample updates them with step $\eta_n=1/\sqrt{n}$:
\begin{equation}\label{eq:moments}
  \mu\leftarrow\mu+\eta_n(\delta-\mu),\qquad v\leftarrow(1-\eta_n)\bigl(v+\eta_n(\delta-\mu_{\mathrm{old}})^2\bigr),
\end{equation}
so the first sample sets $\mu=\delta$ and $v=0$. A session without its own gap sample uses the global moments; if these are empty as well, E0 takes the number of requests per observed session and E2 takes 1\,s as its mean. Given mean $\mu$, variance $v$, and age $a$ since the last arrival on the same axis, models E0 (request axis, $\epsilon=1$) and E2 (wall clock, $\epsilon=10^{-3}$\,s) compute
\begin{equation}\label{eq:wait}
  W=\epsilon+\kappa\,|\mu-a|+(1-\kappa)\,a,\qquad \kappa=\frac{\mu^2}{\mu^2+v+\epsilon^2}.
\end{equation}
The regularity weight $\kappa\in[0,1)$ interpolates between periodic prediction and recency: a regular session ($\kappa\to1$) is cheap to keep near its expected return ($a\approx\mu$) and expensive when the return is far away or long overdue, whereas for an erratic session ($\kappa\to0$) $W$ degrades to its age. For $\mu\gg\epsilon$, $\kappa$ depends approximately only on the coefficient of variation $\sqrt{v}/\mu$, so fast and slow sessions follow the same rule. Following O3, model E1 retains pure recency, $W=1+a^{\mathrm{req}}$; since all models share the groups and retention estimates, even E1 differs from block-level LRU.

\subsection{Online Model Update and Selection}\label{sec:app-select}

\app{} uses one model at a time and switches between requests according to the reuse each model would have achieved. Since 94--98\% of the full blocks of a returning prompt lie within its LCP with the session's previous prompt, the state that model $e$ would induce is summarized by one integer per session: $k_{e,s}$, the number of private blocks from $b_1$ on that $e$ would retain for $s$, with $0\le k_{e,s}\le L_s$ and $\sum_s k_{e,s}\le K-1$ for a pool of $K$ blocks, where one block is reserved for the block that the real cache admits before it evicts.

When request $t$ of session $s$ arrives with LCP $\lambda_t$ ($\lambda_t=0$ for a first request), model $e$ earns the feedback $\hat h_{e,t}=\min(k_{e,s},\lambda_t)$ from its state \emph{before} the arrival, since both prefixes start at $b_1$. After the request is served, \textsc{ShadowAllocate} truncates $k_{e,s}$ to $\hat h_{e,t}$, extends it toward the new prompt length with free budget, and, once the budget is exhausted, reclaims the tail bin of the session that $e$ scores highest, but only while the next position of $s$ ranks as more valuable; ties follow the order of the real cache. The selector accumulates capacity-normalized discounted feedback,
\begin{equation}\label{eq:selector}
  J_{e,t}=(1-\gamma_t)\,J_{e,t-1}+\hat h_{e,t}/K,\qquad \gamma_t=1/\sqrt{t+1},\qquad e_{t+1}=\argmax_{e}J_{e,t},
\end{equation}
with $J_{e,-1}=0$, request indices starting at 0, ties broken in the order E0, E1, E2, and E0 used for the first request. Switching models only rescores the resident blocks of the single real cache. Algorithm~\ref{alg:app} summarizes the procedure.

\begin{algorithm}[t]
\caption{\app{} on a pool of $K$ blocks}\label{alg:app}
\begin{algorithmic}[1]
\Require models $\mathcal{E}=\{\mathrm{E0},\mathrm{E1},\mathrm{E2}\}$, current model $e_t$
\Procedure{Arrive}{$t,s,x$}\Comment{request $t$ of session $s$ with blocks $x$}
  \State $\lambda\gets\lcp(P_s,x)$;\ \ $\hat h_e\gets\min(k_{e,s},\lambda)$ for all $e\in\mathcal{E}$
  \State update $\mu,v$ by Eq.~\eqref{eq:moments} and $q_s$ by Eq.~\eqref{eq:retention}
  \State $\mathcal{O}\gets\mathcal{O}\cup\{b\in\mathcal{P}_s:p_b>\lambda\}$;\ \ $\mathcal{P}_s\gets\mathcal{P}_s\setminus\mathcal{O}$;\ \ $P_s\gets x$
\EndProcedure
\Procedure{Complete}{$t,s$}
  \For{$e\in\mathcal{E}$}
    \State $\textsc{ShadowAllocate}(e,s)$ subject to $\sum_{s'}k_{e,s'}\le K-1$
    \State $J_e\gets(1-\gamma_t)J_e+\hat h_e/K$
  \EndFor
  \State $e_{t+1}\gets\argmax_{e\in\mathcal{E}}J_e$
\EndProcedure
\Procedure{Victim}{}
  \If{$\mathcal{O}\neq\emptyset$} \Return $\argmax_{b\in\mathcal{O}}p_b$
  \EndIf
  \State $C\gets\{\textsc{Tail}(\mathcal{P}_s)\}_s\cup\{\textsc{Lru}(\mathcal{S})\}$
  \State \Return $\argmax_{b\in C}\textsc{Score}_{e_t}(b)$\Comment{Eqs.~\eqref{eq:score},~\eqref{eq:shared}}
\EndProcedure
\end{algorithmic}
\end{algorithm}

\textbf{Complexity.} Per request, \app{} refreshes $S$ return costs in $O(S)$ and runs three shadow allocations in $O(MS\log S)$; a victim costs $O(\log(K+S))$. Metadata consist of a few scalars per session and one group pointer per cached block, independent of prompt length, and no constant is tuned per workload or capacity.

\section{Evaluation}\label{sec:eval}

\subsection{Setup}\label{sec:setup}

\textbf{Implementation.} We implement \sys{} in vLLM~\cite{kwon2023pagedattention} 0.30.0 on its KV connector for the corresponding Mooncake 0.3.14 release and \app{} in the eviction path of the Mooncake store, where it replaces the victim order applied once usage crosses the high watermark. For the policy study, \app{} and all baselines are also implemented in a trace-driven simulator with identical rules.

\textbf{Serving.} One server with four Ascend 910B NPUs (64\,GB HBM each) serves Qwen3-30B-A3B-Instruct-2507~\cite{yang2025qwen3}, a mixture-of-experts model, as four DP instances with expert parallelism of 4, a 204{,}800-token context, a prefill budget of 16{,}384 tokens per step, 90\% HBM utilization, and 128-token blocks. The host tier is a Mooncake store with 30\,GB per instance (120\,GB in total), a 95\% high watermark, and a 5\% eviction ratio. The engine's default load balancer dispatches requests except in Section~\ref{sec:eval-affinity}. The client replays each trace through eight concurrent slots, issues a turn only after its parent completes; every run starts with cold caches. \emph{Base} is the stock connector (write-through stores, anchored lookup, LRU in both tiers); \emph{\app{}} replaces only the host pool's victim order; \emph{\sys{}} enables global sharing (G), eviction-triggered demotion (L), and drop-after-load (D); \emph{\sys{}+\app{}} combines both. Without a host tier, \sys{} reduces to G.

\textbf{Simulation.} The simulator replays the traces from cold caches at capacities of 4K--128K 16-token blocks and admits every miss. Its metric is the \emph{contiguous-prefix hit rate}, the fraction of prompt tokens in each request's leading run of hits, since an engine can reuse only that run. Besides block-level LRU (LRU-B)~\cite{kwon2023pagedattention}, we evaluate block-level adaptations of the policies in Section~\ref{sec:related}: LRU-RT, the timestamp order of UniCache~\cite{ouyang2026unicache} with ties toward higher positions; WA-Online~\cite{wang2025wild}, fitted online with a 60\,s lifespan; RR-Tail, the tail rotation of RR-Evict~\cite{pan2026rrevict}; and \app{}-E0, which freezes the \app{} selector at E0.

\subsection{Workloads}\label{sec:workloads}

We build four agentic workloads from public trajectories: Codex on SWE-bench Pro~\cite{inferactcodex}, OpenHands on SWE-rebench~\cite{nebiusrebench}, SWE-agent~\cite{nebiussweagent}, and the CacheWise coding-agent traces (CATraces)~\cite{cachewisetraces}. Each trajectory forms a session and each assistant turn a request whose prompt is the full preceding history, rendered with the Qwen chat template and tokenizer, so all systems receive identical token sequences. CATraces publishes token counts rather than prompt text, so each reconstructed call shares with the previous call of its session as many leading tokens as its recorded cache-read count, and the remaining tokens are generated deterministically from hashes. Following the trace-driven workload construction of UniCache~\cite{ouyang2026unicache}, session starts form a Poisson process, and each follow-up turn is issued after a think time that follows the completion of the previous turn; CATraces keeps its recorded intra-session offsets. The simulator uses the first 100 complete sessions per source (80 for CATraces). In serving, Codex, SWE-rebench, CATraces, and SWE-agent comprise 2{,}690, 6{,}605, 5{,}418, and 2{,}399 requests with mean prompts of 70.2K, 33.4K, 81.8K, and 11.2K tokens. We will release the processing and replay tools.

\begin{table}[t]
\centering
\caption{End-to-end serving with a host tier (Mooncake, 120\,GB). TTFT: mean and P95 (s); $\Delta$: change of mean TTFT relative to Base; Local, Peer, Host: prompt blocks served from the serving instance's HBM, another instance's HBM, and the host pool (\%).}
\label{tab:serving}
\footnotesize
\setlength{\tabcolsep}{2.4pt}
\begin{tabular}{@{}l rcrrrr rcrrrr@{}}
\toprule
 & \multicolumn{6}{c}{Codex} & \multicolumn{6}{c}{SWE-rebench}\\
\cmidrule(lr){2-7}\cmidrule(l){8-13}
Config & TTFT & $\Delta$ & P95 & Local & Peer & Host & TTFT & $\Delta$ & P95 & Local & Peer & Host\\
\midrule
Base          & 24.73 & --        & 80.73 & 24.3 &  0.0 & 15.8 & 4.21 & --        & 15.40 & 40.2 &  0.0 & 25.9\\
\app{}        & 22.36 & $-9.6\%$  & 69.34 & 24.1 &  0.0 & 24.1 & 2.76 & $-34.4\%$ & 11.07 & 41.9 &  0.0 & 36.7\\
\sys{}        & \textbf{15.31} & $\mathbf{-38.1\%}$ & \textbf{59.47} & 21.8 & 35.3 &  9.7 & \textbf{2.64} & $\mathbf{-37.2\%}$ & \textbf{10.57} & 35.7 & 42.6 & 4.8\\
\sys{}+\app{} & 15.45 & $-37.5\%$ & 60.36 & 21.6 & 35.2 & 10.3 & 2.70 & $-35.8\%$ & 10.84 & 35.7 & 42.4 & 4.6\\
\midrule
 & \multicolumn{6}{c}{CATraces} & \multicolumn{6}{c}{SWE-agent}\\
\cmidrule(lr){2-7}\cmidrule(l){8-13}
Base          & 8.63 & --        & 46.54 & 70.2 &  0.0 & 15.1 & 0.423 & --        & 0.831 & 79.6 &  0.0 & 15.2\\
\app{}        & 8.53 & $-1.1\%$  & 44.67 & 70.2 &  0.0 & 16.3 & \textbf{0.415} & $\mathbf{-1.9\%}$ & \textbf{0.797} & 79.1 &  0.0 & 15.6\\
\sys{}        & \textbf{6.10} & $\mathbf{-29.3\%}$ & \textbf{26.07} & 64.9 & 24.1 &  2.6 & 0.464 & $+9.7\%$  & 1.037 & 50.3 & 42.1 & 2.1\\
\sys{}+\app{} & 6.24 & $-27.7\%$ & 26.57 & 64.9 & 23.9 & 2.3 & 0.472 & $+11.6\%$ & 1.050 & 50.5 & 42.0 & 1.8\\
\bottomrule
\end{tabular}
\end{table}

\subsection{End-to-End Serving with a Host Tier}\label{sec:eval-host}

\textbf{\sys{}.} On Codex, SWE-rebench, and CATraces, \sys{} reduces mean TTFT by 29.3--38.1\% and P95 TTFT by 26.3--44.0\% (Table~\ref{tab:serving}). The cache hit rate rises accordingly, e.g., from 40.2\% to 66.8\% on Codex, and the additional hits come from peer HBM, which serves 24.1--42.6\% of prompt blocks, while local hits decrease slightly: under load-based dispatching, consecutive turns of a session often run on different instances, and \sys{} reads the prefix from the HBM of the previous instance instead of reloading or recomputing it.

\textbf{\app{}.} The HBM pools of DP instances are managed by isolated engine processes, which makes a complete \app{} implementation across them difficult in practice; we therefore deploy \app{} on the shared host pool. Applied alone, it reduces mean TTFT by up to 34.4\% by retaining more reusable prefixes in the contended pool: host hits rise from 15.8\% to 24.1\% on Codex and from 25.9\% to 36.7\% on SWE-rebench, where \app{} comes close to \sys{} (2.76 vs.\ 2.64\,s). On CATraces and SWE-agent, HBM already serves 70.2\% and 79.6\% of prompt blocks, which leaves the host pool little reuse to recover (TTFT $-1.1\%$ and $-1.9\%$). \sys{} shifts most reuse into pooled HBM, so with both enabled the host pool serves only 1.8--10.3\% of prompt blocks, and \sys{}+\app{} performs within 2.3\% of \sys{}.

\begin{figure}[t]
  \centering
\tikzset{
  simbase/.style={line width=0.6pt, mark size=1.1pt, opacity=0.8},
  simappe0/.style={cAPP, line width=1.0pt, dashed, mark=square*, mark size=2.0pt, mark options={solid, fill=white, line width=0.9pt}},
  simapp/.style={cRed, line width=1.5pt, mark=*, mark size=1.7pt}}
\begin{tikzpicture}
\begin{groupplot}[
  group style={group size=4 by 1, horizontal sep=0.4cm, y descriptions at=edge left},
  width=3.95cm, height=3.3cm,
  xmode=log, log basis x=2,
  xtick={4,16,32,64,128}, xticklabels={4,16,32,64,128},
  x tick label style={font=\scriptsize, inner sep=1pt},
  y tick label style={font=\scriptsize},
  ymin=0, ymax=100, ytick={0,25,50,75,100},
  ylabel={\scriptsize Contig.\ prefix hit (\%)}, ylabel style={yshift=-3pt},
  title style={font=\small, at={(0.5,1)}, anchor=south, yshift=-1pt},
  grid=major, grid style={black!10},
  legend style={font=\scriptsize, draw=none, legend columns=6, column sep=5pt},
]
\nextgroupplot[title={Codex}, legend to name=simlegend]
  \addplot[simbase, cGray, mark=o]         table[x=capk,y=lrub, col sep=comma]{data/sim_codex.csv};
  \addplot[simbase, black, mark=x]         table[x=capk,y=lrurt,col sep=comma]{data/sim_codex.csv};
  \addplot[simbase, cRemote, mark=triangle] table[x=capk,y=wa,   col sep=comma]{data/sim_codex.csv};
  \addplot[simbase, cCPU, mark=diamond]    table[x=capk,y=rr,   col sep=comma]{data/sim_codex.csv};
  \addplot[simapp]                         table[x=capk,y=app,  col sep=comma]{data/sim_codex.csv};
  \addplot[simappe0]                       table[x=capk,y=appe0,col sep=comma]{data/sim_codex.csv};
  \legend{LRU-B, LRU-RT, WA-Online, RR-Tail, \textbf{\app{}}, \textbf{\app{}-E0}}
\nextgroupplot[title={SWE-rebench}]
  \addplot[simbase, cGray, mark=o]         table[x=capk,y=lrub, col sep=comma]{data/sim_swerebench.csv};
  \addplot[simbase, black, mark=x]         table[x=capk,y=lrurt,col sep=comma]{data/sim_swerebench.csv};
  \addplot[simbase, cRemote, mark=triangle] table[x=capk,y=wa,   col sep=comma]{data/sim_swerebench.csv};
  \addplot[simbase, cCPU, mark=diamond]    table[x=capk,y=rr,   col sep=comma]{data/sim_swerebench.csv};
  \addplot[simapp]                         table[x=capk,y=app,  col sep=comma]{data/sim_swerebench.csv};
  \addplot[simappe0]                       table[x=capk,y=appe0,col sep=comma]{data/sim_swerebench.csv};
\nextgroupplot[title={CATraces}]
  \addplot[simbase, cGray, mark=o]         table[x=capk,y=lrub, col sep=comma]{data/sim_catraces.csv};
  \addplot[simbase, black, mark=x]         table[x=capk,y=lrurt,col sep=comma]{data/sim_catraces.csv};
  \addplot[simbase, cRemote, mark=triangle] table[x=capk,y=wa,   col sep=comma]{data/sim_catraces.csv};
  \addplot[simbase, cCPU, mark=diamond]    table[x=capk,y=rr,   col sep=comma]{data/sim_catraces.csv};
  \addplot[simapp]                         table[x=capk,y=app,  col sep=comma]{data/sim_catraces.csv};
  \addplot[simappe0]                       table[x=capk,y=appe0,col sep=comma]{data/sim_catraces.csv};
\nextgroupplot[title={SWE-agent}]
  \addplot[simbase, cGray, mark=o]         table[x=capk,y=lrub, col sep=comma]{data/sim_sweagent.csv};
  \addplot[simbase, black, mark=x]         table[x=capk,y=lrurt,col sep=comma]{data/sim_sweagent.csv};
  \addplot[simbase, cRemote, mark=triangle] table[x=capk,y=wa,   col sep=comma]{data/sim_sweagent.csv};
  \addplot[simbase, cCPU, mark=diamond]    table[x=capk,y=rr,   col sep=comma]{data/sim_sweagent.csv};
  \addplot[simapp]                         table[x=capk,y=app,  col sep=comma]{data/sim_sweagent.csv};
  \addplot[simappe0]                       table[x=capk,y=appe0,col sep=comma]{data/sim_sweagent.csv};
\end{groupplot}
\node[anchor=south] at ($(group c1r1.north)!0.5!(group c4r1.north)+(0,0.45)$) {\pgfplotslegendfromname{simlegend}};
\node[font=\scriptsize] at ($(group c1r1.south)!0.5!(group c4r1.south)+(0,-0.6)$) {cache capacity (K blocks of 16 tokens)};
\end{tikzpicture}
  \caption{Contiguous-prefix hit rate versus cache capacity in trace-driven simulation.}
  \label{fig:sim}
\end{figure}
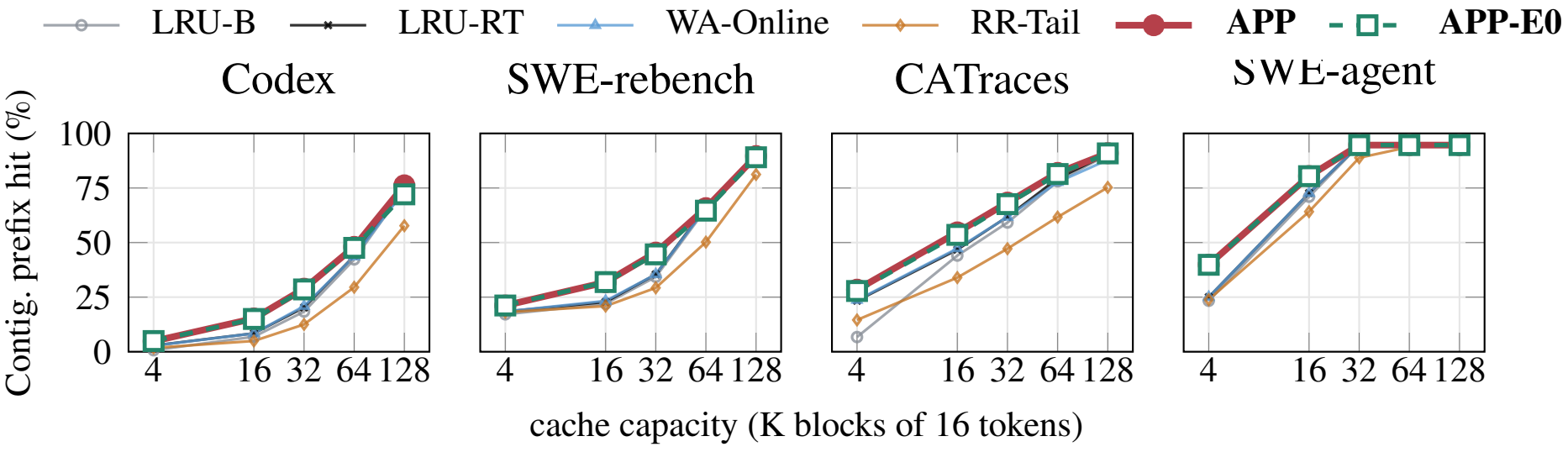

\textbf{Workloads near the reuse ceiling.} SWE-agent has short prompts and a small working set: in simulation, all policies except RR-Tail reach approximately 94.65\% at capacities of 32K blocks and above (Fig.~\ref{fig:sim}), and the serving baseline, at 94.7\%, is also near saturation. \sys{} shifts hits from the host pool to peer HBM (42.1\% of prompt blocks), but the total has little room to grow, so its per-request work (directory lookups, peer transfers, and eviction-time writes) appears as a 41\,ms (9.7\%) increase in mean TTFT. Without a host tier, where headroom exists, \sys{} reduces the TTFT of SWE-agent by 13.8\%.

\begin{table}[t]
\centering
\caption{Ablation of \sys{} with a host tier (G: global HBM sharing; L: demotion; D: drop-after-load). $\Delta$: change of mean TTFT relative to Base; Total: all cache hits (\%); other columns as in Table~\ref{tab:serving}.}
\label{tab:ablation}
\footnotesize
\setlength{\tabcolsep}{2.4pt}
\begin{tabular}{@{}l rrrrrrr rrrrrrr@{}}
\toprule
 & \multicolumn{7}{c}{SWE-rebench} & \multicolumn{7}{c}{SWE-agent}\\
\cmidrule(lr){2-8}\cmidrule(l){9-15}
Config & TTFT & $\Delta$ & P95 & Local & Peer & Host & Total & TTFT & $\Delta$ & P95 & Local & Peer & Host & Total\\
\midrule
Base            & 4.21 & --        & 15.40 & 40.2 &  0.0 & 25.9 & 66.1 & 0.423 & --        & 0.831 & 79.6 &  0.0 & 15.2 & 94.7\\
L+D             & 5.09 & $+21.0\%$ & 18.04 & 39.4 &  0.0 & 17.7 & 57.0 & 0.630 & $+48.9\%$ & 1.733 & 79.7 &  0.0 &  2.2 & 81.9\\
G               & 2.92 & $-30.6\%$ & 11.72 & 35.4 & 42.2 &  1.5 & 78.9 & 0.459 & $+8.5\%$  & 0.943 & 49.5 & 42.8 &  2.5 & 94.8\\
G+L             & 2.62 & $-37.8\%$ & 10.74 & 35.6 & 41.8 &  4.9 & 82.3 & 0.466 & $+10.2\%$ & 1.001 & 48.4 & 43.3 &  3.0 & 94.6\\
G+L+D (\sys{})  & 2.64 & $-37.2\%$ & 10.57 & 35.7 & 42.6 &  4.8 & 83.0 & 0.464 & $+9.7\%$  & 1.037 & 50.3 & 42.1 &  2.1 & 94.5\\
\bottomrule
\end{tabular}
\end{table}

\begin{table}[t]
\centering
\caption{Session-affinity routing (Aff) with a host tier; Base and \sys{} under default routing are listed in Table~\ref{tab:serving}. $\Delta$: change of mean TTFT relative to Base with default routing; Total: all cache hits (\%); other columns as in Table~\ref{tab:serving}.}
\label{tab:affinity}
\footnotesize
\setlength{\tabcolsep}{3.2pt}
\begin{tabular}{@{}ll rrrrrrr@{}}
\toprule
Workload & Config & TTFT & $\Delta$ & P95 & Local & Peer & Host & Total\\
\midrule
\multirow{2}{*}{Codex}       & Base+Aff     & 20.33 & $-17.8\%$ & 78.47 & 58.6 &  0.0 &  1.0 & 59.6\\
                             & \sys{}+Aff   & \textbf{14.62} & $\mathbf{-40.9\%}$ & 59.83 & 58.5 &  0.0 & 12.9 & 71.5\\
\midrule
\multirow{2}{*}{SWE-rebench} & Base+Aff     &  2.48 & $-41.2\%$ & 11.25 & 80.9 &  0.0 &  0.4 & 81.3\\
                             & \sys{}+Aff   & \textbf{1.76} & $\mathbf{-58.3\%}$ & 8.55 & 80.6 &  0.0 &  8.3 & 89.0\\
\midrule
\multirow{2}{*}{CATraces}    & Base+Aff     &  5.65 & $-34.5\%$ & 27.15 & 91.1 &  0.0 &  0.9 & 92.0\\
                             & \sys{}+Aff   &  \textbf{4.68} & $\mathbf{-45.8\%}$ & 20.12 & 91.6 &  0.0 &  1.7 & 93.3\\
\midrule
\multirow{2}{*}{SWE-agent}   & Base+Aff     & \textbf{0.361} & $\mathbf{-14.6\%}$ & 0.658 & 94.7 &  0.0 &  0.0 & 94.8\\
                             & \sys{}+Aff   & 0.391 & $-7.6\%$  & 0.698 & 94.7 &  0.0 &  0.0 & 94.8\\
\bottomrule
\end{tabular}
\end{table}

\begin{table}[t]
\centering
\caption{Serving without a host tier, where \sys{} reduces to global HBM sharing. Total: Local+Peer (\%); other columns as in Table~\ref{tab:serving}.}
\label{tab:nohost}
\footnotesize
\setlength{\tabcolsep}{2.4pt}
\begin{tabular}{@{}l rcrrrr rcrrrr@{}}
\toprule
 & \multicolumn{6}{c}{Codex} & \multicolumn{6}{c}{SWE-rebench}\\
\cmidrule(lr){2-7}\cmidrule(l){8-13}
Config & TTFT & $\Delta$ & P95 & Local & Peer & Total & TTFT & $\Delta$ & P95 & Local & Peer & Total\\
\midrule
Base   & 31.55 & --        & 95.97 & 23.2 &  0.0 & 23.2 & 6.43 & --        & 20.47 & 40.6 &  0.0 & 40.6\\
\sys{} & \textbf{19.30} & $\mathbf{-38.8\%}$ & \textbf{69.60} & 20.9 & 35.0 & 55.9 & \textbf{3.12} & $\mathbf{-51.5\%}$ & \textbf{12.18} & 34.6 & 42.6 & 77.2\\
\midrule
 & \multicolumn{6}{c}{CATraces} & \multicolumn{6}{c}{SWE-agent}\\
\cmidrule(lr){2-7}\cmidrule(l){8-13}
Base   & 15.49 & --        & 74.46 & 69.4 &  0.0 & 69.4 & 0.663 & --        & 1.870 & 79.3 &  0.0 & 79.3\\
\sys{} & \textbf{8.04} & $\mathbf{-48.1\%}$ & \textbf{42.31} & 64.1 & 23.7 & 87.8 & \textbf{0.571} & $\mathbf{-13.8\%}$ & \textbf{1.381} & 49.1 & 42.5 & 91.6\\
\bottomrule
\end{tabular}
\end{table}

\subsection{Ablations}\label{sec:eval-ablation}\label{sec:eval-affinity}\label{sec:eval-nohost}

\textbf{\sys{} mechanisms.} Table~\ref{tab:ablation} enables the \sys{} mechanisms step by step and adds L+D without global sharing. Global sharing contributes the largest step (SWE-rebench: hit rate 66.1\%$\to$78.9\%, mean TTFT $-30.6\%$), while host hits collapse from 25.9\% to 1.5\% because the write-through host copies largely duplicate HBM-resident blocks. Demotion turns the host pool from a mirror into an extension that holds the blocks HBM evicts (host hits 4.9\%, TTFT $-37.8\%$), and drop-after-load adds 0.7 hit points at equal latency, as host loads involve only about 5\% of blocks once G and L are active. Without global sharing, demotion and drop-after-load \emph{reduce} the hit rate below Base (66.1\%$\to$57.0\% on SWE-rebench and 94.7\%$\to$81.9\% on SWE-agent) and increase mean TTFT by 21.0\% and 48.9\%: under load-based dispatching, a block still cached in one instance is absent from the host pool and therefore unreachable for the others, as Eq.~\eqref{eq:frontier} predicts. Under such dispatching, cross-tier deduplication needs global reachability to preserve reuse.

\textbf{Session-affinity routing.} Table~\ref{tab:affinity} evaluates session-affinity routing (Aff), which pins all requests of a session to one instance, alone and combined with \sys{}. Affinity alone keeps each session's prefix in local HBM and reduces the mean TTFT of Base by 14.6--41.2\%. Its comparison with \sys{} under default routing depends on the workload: on SWE-rebench and CATraces, Base+Aff attains a lower mean TTFT (2.48 vs.\ 2.64\,s and 5.65 vs.\ 6.10\,s) but a higher P95 TTFT (11.25 vs.\ 10.57\,s and 27.15 vs.\ 26.07\,s); on Codex, \sys{} serves more prompt blocks from cache (66.8\% vs.\ 59.6\%) and attains a 24.7\% lower mean TTFT. The two approaches combine well. Under affinity routing, peer HBM serves no prompt blocks, so the gains of \sys{} come mainly from cross-tier residency: the host pool holds blocks evicted from HBM rather than mirrors of HBM-resident blocks. Relative to Base+Aff, \sys{}+Aff raises host hits from 1.0\% to 12.9\% on Codex and from 0.4\% to 8.3\% on SWE-rebench, and reduces mean TTFT by 28.1\%, 29.1\%, and 17.2\% on Codex, SWE-rebench, and CATraces, attaining the lowest mean TTFT of all configurations on these three workloads; on SWE-rebench, it also lowers P95 TTFT to 8.55\,s, below both Base+Aff and \sys{}. On SWE-agent, which is near its reuse ceiling, \sys{}+Aff is 8.3\% slower than Base+Aff, in line with the per-request overhead observed in Section~\ref{sec:eval-host}.

\textbf{Serving without a host tier.} Here, global sharing is the only active part of \sys{}, which isolates the effect of pooling HBM across instances. It raises the hit rate by 12.3--36.6 points and reduces mean TTFT by 13.8--51.5\% across the four workloads (Table~\ref{tab:nohost}). Pooling HBM is worth more than a large mirrored host tier: on all three long-context workloads, \sys{} without host memory attains a lower mean TTFT than Base with 120\,GB of it (e.g., 19.30 vs.\ 24.73\,s on Codex).

\subsection{Eviction Policy in Simulation}\label{sec:eval-sim}

Averaged over the 20 workload--capacity points of Fig.~\ref{fig:sim}, LRU-B, LRU-RT~\cite{ouyang2026unicache}, WA-Online~\cite{wang2025wild}, RR-Tail~\cite{pan2026rrevict}, \app{}-E0, and \app{} reach contiguous-prefix hit rates of 51.4\%, 53.3\%, 53.1\%, 45.2\%, 57.3\%, and 57.8\%, respectively. \app{} is 6.40 points above LRU-B with no loss at any point and 4.44 points above the stronger LRU-RT. The gains concentrate where capacity is scarce relative to the working set (e.g., 18.4\%$\to$28.9\% on Codex at 32K blocks and 6.7\%$\to$28.4\% on CATraces at 4K blocks). Most policies approach similar hit rates as capacity grows, while RR-Tail remains lower on three workloads at the largest tested capacity; all policies saturate on SWE-agent. WA-Online performs close to LRU-RT, and the uniform tail-reclamation rule of RR-Tail differs from the reuse-aware ranking of \app{}.

\textbf{Structure versus adaptation.} \app{}-E0 already gains 5.87 points over LRU-B, so the session-tail structure with the regularity-weighted return cost provides most of the benefit. The selector adds 0.53 points on average and up to 4.13 points (Codex at 128K blocks), where it shifts toward recency: E1 serves 64\% of the requests at 128K blocks but 4\% at 32K blocks, consistent with O3. With 200 and 400 replayed sessions, the average advantage over LRU-B grows from 5.46 to 7.58 and 8.00 points on the three text-based workloads.

\section{Related Work}\label{sec:related}

\textbf{KV cache reuse and tiering.} Block-based prefix caching in vLLM~\cite{kwon2023pagedattention} and radix-tree caching in SGLang~\cite{zheng2024sglang} reuse KV state within one instance and evict in LRU order, as the HBM tier of our baseline does. CachedAttention~\cite{gao2024cachedattention} keeps multi-turn KV state in host memory and disk, Mooncake~\cite{qin2025mooncake} and LMCache~\cite{liu2025lmcache} provide KV stores shared across a cluster and across engines, and Strata~\cite{xie2026strata} optimizes hierarchical caching and transfer of long contexts. These systems enlarge and expose the capacity available to KV state; \sys{} is complementary and changes which copies the tiers hold and which instances can reach them, so that the same capacity holds more distinct, reachable prefixes.

\textbf{Cache-aware scheduling.} Preble~\cite{srivatsa2025preble} schedules prompts across instances to raise local KV reuse and co-optimizes this reuse with load balancing. Cache-affinity routing has to balance locality against instance load, and routing that favors cache affinity too strongly can leave instances unevenly loaded, while \sys{} enables cross-instance reuse under whichever dispatch policy is in place; Section~\ref{sec:eval-affinity} evaluates session affinity, the simplest cache-affinity policy, alone and combined with \sys{}.

\textbf{Prefix-cache eviction.} Based on traces of a large cloud provider, KVCache-in-the-wild~\cite{wang2025wild} estimates, per request category, the probability that a block is reused within a finite lifespan, evicting the least likely block first and breaking ties toward later positions. UniCache~\cite{ouyang2026unicache} assigns heterogeneous request types queues with their own local orders and weights the queues by their recent hit efficiency; on agent-only traffic, its released implementation reduces to a single queue ordered by request timestamp. RR-Evict~\cite{pan2026rrevict} rotates eviction across idle agent trajectories and reclaims one tail segment at a time, so that more trajectories keep part of their prefix. These policies rely only on online metadata and serve as our simulation baselines (Section~\ref{sec:setup}). Learned prefix caching (LPC)~\cite{yang2025lpc} uses a learned predictor over conversation content, while KVFlow~\cite{pan2025kvflow} exploits the workflow graph of multi-agent applications. \app{} requires neither and, from the same online metadata as the baselines, additionally accounts for rewritten suffixes, competing-request return distances, and online model selection.

\textbf{Buffer management.} Replacement policies evolved from LRU-K~\cite{oneil1993lruk} and ARC~\cite{megiddo2003arc} to expert-based policies such as LeCaR~\cite{vietri2018lecar} and CACHEUS~\cite{rodriguez2021cacheus}, which choose among replacement experts online as the \app{} selector chooses among return-time models, and to learned selective retention in SL-Cache~\cite{zhang2026slcache}. Tiered buffer managers migrate pages across memory tiers~\cite{zhou2021spitfire,hao2024tiered,tan2026adaslice}. \sys{} applies exclusive caching, which fills a lower level with the victims of the upper one~\cite{wong2002exclusive}, to HBM and host memory, and cooperative caching, which serves local misses from peer memory~\cite{dahlin1994cooperative}, to the HBM pools of serving instances. Unlike pages, KV blocks have prefix-closed utility, which both \sys{} and \app{} take into account.

\section{Conclusion}\label{sec:conclusion}

The benefit of KV caching in multi-instance agentic serving depends on how much reusable prefix a fixed global memory budget delivers to each request. \sys{} manages each KV block as one globally reachable logical object across HBM and host memory, and \app{} decides which prefixes the resulting pool retains. On four agentic coding workloads, \sys{} reduces mean TTFT by up to 38\% with a host tier and 52\% without one and remains beneficial on top of session-affinity routing on the three long-context workloads, while \app{} alone reduces it by up to 34\%. Future work includes extending \app{} to the HBM pools of DP instances, which requires coordinating eviction across their isolated engine processes.

\bibliographystyle{plain}
\bibliography{references}
\end{document}